\documentclass[10pt,amsmath,amssymb,nofootinbib,twoside,twocolumn,superscriptaddress,floats,floatfix,aps,prd,preprintnumbers]{revtex4-2}

\usepackage{graphicx,epsfig}
\usepackage{amsthm,amsfonts}
\usepackage{mathrsfs}
\usepackage{bm}
\usepackage[inline]{enumitem}
\usepackage{tensor}
\usepackage[linktocpage]{hyperref}
\usepackage[capitalise]{cleveref}
\usepackage[dvipsnames]{xcolor}
\usepackage{url}
\usepackage{xspace}
\usepackage{comment}
\usepackage{ dsfont }
\usepackage[normalem]{ulem}
\usepackage{subfigure}
\hypersetup{
    colorlinks=true,
    linkcolor=red,
    citecolor=blue,
    filecolor=black,
    urlcolor=blue,
    pdfauthor={M. Cadoni, A. P. Sanna, M. Tuveri},
    pdftitle={Quantum speed limit in thermal time and the price of resolvable records}
}

\newcommand{\ee}{\text{e}}
\newcommand{\dd}{\text{d}}

\newcommand{\sapienza}{Dipartimento di Fisica, Sapienza Università 
	di Roma, Piazzale Aldo Moro 5, 00185, Roma, Italy}
\newcommand{\infn}{INFN, Sezione di Roma, Piazzale Aldo Moro 2, 00185, Roma, Italy}
\newcommand{\infnCa}{INFN Sezione di Cagliari, Cittadella Universitaria, 09042 Monserrato (CA), Italy}
\newcommand{\Unica}{Dipartimento di Fisica, University of Cagliari, Cittadella Universitaria, 09042 Monserrato (CA), Italy}

\allowdisplaybreaks

\begin{document}

\author{Mariano~Cadoni}
\affiliation{\Unica}\affiliation{\infnCa}

\author{Andrea~P.~Sanna}
\email[Corresponding author: ]{asanna@roma1.infn.it}
\affiliation{\sapienza}\affiliation{\infn}

\author{Matteo~Tuveri}
\affiliation{\Unica}\affiliation{\infnCa}

\title{
Quantum speed limit in thermal time and the price of resolvable records
}

\begin{abstract}
For a system in equilibrium at temperature $T$, one unit of modular flow lasts the thermal time $\tau_\beta=\hbar/k_BT$. We show that in one thermal time a state can move, in Bures angle, by no more than the uncertainty $\Delta K$ of the modular Hamiltonian $K$, i.e., the fluctuation of the entropy operator in nats; the quantum Fisher information gives a tighter bound that discards its classical part. The argument runs entirely in real time. Near equilibrium, populations in the eigenbasis of $K$ fix the first-order entropy change, while coherences between its eigenspaces fix the leading Fisher information: the speed limit is set by an entropy fluctuation, not by an entropy change. A record that becomes fully distinguishable within one thermal time must carry at least $(\pi/2)k_BT$, both in energy uncertainty and in mean energy above the ground state. For an accelerated observer this implies $a\le4c\Delta E/\hbar$ and a layer of proper thickness $\hbar c/2E$ above the horizon where such records cannot be resolved within a local thermal time.
\end{abstract}

\maketitle

\section{Introduction}

A quantum system cannot become distinguishable from its initial state arbitrarily fast. The Mandelstam--Tamm bound limits the rate by the energy uncertainty~\cite{MandelstamTamm1945}, the Margolus--Levitin bound by the mean energy above the ground state~\cite{MargolusLevitin1998}, and both have geometric forms in which the distance travelled in state space is compared with the length of the path~\cite{AnandanAharonov1990,Uhlmann1992,Taddei2013,delCampo2013,DeffnerCampbell2017}. These bounds are usually stated in an external time. A system at equilibrium, however, carries a time of its own: the parameter of its modular flow, which advances at the rate $k_BT/\hbar$ relative to the time that generates its evolution~\cite{Takesaki1970,ConnesRovelli1994,Haag1996}. One unit of modular parameter is the thermal time $\tau_\beta=\hbar\beta$, with $\beta=1/k_BT$. For the vacuum seen by a uniformly accelerated observer the modular flow is the boost~\cite{BisognanoWichmann1975}, and the thermal time is the period of the Euclidean continuation that gives the Unruh temperature~\cite{Unruh1976,GibbonsHawking1977,Crispino2008}.


It is natural to ask how far a state can move in its own thermal time. The form of $\tau_\beta$ could point to thermodynamics. Since $k_BT=\hbar/\tau_\beta$, temperature is the energy scale set by the thermal time, and an energy $E$ acting over one thermal time corresponds to the dimensionless number $E\tau_\beta/\hbar=E/k_BT$. This is the same combination that, in the Clausius relation $\delta S=\delta Q/(k_B T)$, turns a heat into a change of entropy in units of $k_B$. Over one thermal time, the Mandelstam--Tamm bound constrains the energy uncertainty precisely through $\Delta E/k_BT$. This suggests a tempting route: obtain the bound by continuing to imaginary time over one period of the thermal circle, and read $\Delta E/(k_B T)$ as a change of entropy. This approach, however, faces two shortcomings. Evolution in imaginary time is not unitary, while speed limits rest on unitarity; and the energy uncertainty is not a heat exchanged. 

In this Letter we answer the question entirely in real time. The thermal time enters as one unit of modular flow, and the quantity that limits the motion is the uncertainty of the modular Hamiltonian, i.e., the fluctuation of the entropy operator in nats. Entropy does enter, then, but through its fluctuation, not through its variation, as suggested by the na\"ive argument. Near equilibrium this uncertainty and the entropy turn out to be carried by different matrix elements of a perturbation, coherences and populations respectively, namely its off-diagonal and diagonal entries in the energy basis. 

We then consider records, physical systems such as a memory cell or a detector whose state changes in response to an event. We call the record fully resolved when the final state is orthogonal to the initial one, so that a single-shot measurement can distinguish them with certainty. We ask how much energy a record must carry to become fully distinguishable within one thermal time. Finally, we follow the answer to uniformly accelerated observers and to the vicinity of their horizon.

\section{The thermal time of a reference state}

Let $\sigma$ be a faithful state of a finite-dimensional system, i.e., a density matrix with nonzero eigenvalues, which serves as reference. Writing $\sigma=\ee^{-K}$ defines the modular Hamiltonian $K=-\ln\sigma$, a dimensionless operator with eigenvalues $\kappa_j$, related to the eigenvalues of $\sigma$ by $\lambda_j=\ee^{-\kappa_j}$. It generates a flow, $\rho\mapsto\rho_s=\ee^{-iKs}\rho\,\ee^{iKs}$, that leaves the reference invariant. For a generic reference, the modular parameter $s$ is a dimensionless label with no direct physical meaning. Gibbs states, $\sigma=\ee^{-\beta H}/Z$, form a subclass for which the modular flow becomes evolution in physical time. In that case, $K=\beta H+\ln Z$, and the flow is ordinary time evolution generated by $H$, run for the time $t=\hbar\beta s$. This property in fact characterizes equilibrium states~\cite{Takesaki1970,ConnesRovelli1994}. One unit of modular parameter therefore lasts the thermal time $\tau_\beta = \hbar \beta$: the colder the reference, the longer its unit of time.

The average of $K$ in the reference, $\mathrm{tr}\,\sigma K=-\sum_j\lambda_j\ln\lambda_j$, is the von Neumann entropy of $\sigma$. In another state $\rho$, its uncertainty
\begin{equation}
\Delta K_\rho=\left[\mathrm{tr}\,\rho K^2-(\mathrm{tr}\,\rho K)^2\right]^{1/2}
\end{equation}
measures, in nats, how much the entropy operator of the reference fluctuates in $\rho$. For a Gibbs reference, $\Delta K_\rho=\beta\,\Delta H_\rho$ is the energy uncertainty of $\rho$ in units of $k_BT$. In the reference itself, on the other hand, the variance $(\Delta K_\sigma)^2$ is the heat capacity in units of $k_B$, a quantity also known as the capacity of entanglement~\cite{YaoQi2010,deBoer2019}.

\section{How far a state moves in one thermal time}

To say how far a state has moved, we need a measure of how different two quantum states are. A standard choice is the fidelity, which quantifies their overlap. For pure states it is simply $|\langle\psi|\phi\rangle|$, and for mixed states it generalizes to the root fidelity $F(\rho, \rho')=\mathrm{tr}\,\big|\sqrt\rho\sqrt{\rho'}\big|$. It equals $1$ for identical states and $0$ for orthogonal ones, which a single measurement can tell apart with certainty. Its geometric counterpart is the Bures angle $L(\rho, \rho')=\arccos F(\rho, \rho')$, which for pure states is just the angle between the two state vectors: it vanishes for identical states and reaches $\pi/2$ for orthogonal ones.

The Bures angle can also be interpreted as a distance in the space of states. For two nearby states, $\rho$ and $\rho+\dd\rho$, it reduces to the line element of the Bures metric~\cite{Bures1969,Uhlmann1992},
\begin{equation}
\dd s_B^2=\frac{1}{2}\sum_{j,k}\frac{|\dd\rho_{jk}|^2}{p_j+p_k}\, ,
\label{eq:bures}
\end{equation}
written in the eigenbasis of $\rho$, with eigenvalues $p_j$; for pure states this is the Fubini--Study metric~\cite{Fubini1904,Study1905}. $L(\rho, \rho')$, then, corresponds to the geodesic distance between $\rho$ and $\rho'$ in the metric~\eqref{eq:bures}.

Consider now a family of states generated by a Hermitian operator $G$, $\rho_\theta=\ee^{-iG\theta}\rho\,\ee^{iG\theta}$. Along it $\dd\rho_{jk}=-i(p_k-p_j)G_{jk}\,\dd\theta$, and \cref{eq:bures} gives $\dd s_B=\frac{1}{2}\sqrt{F_Q[\rho, G]}\,\dd\theta$, where
\begin{equation}
F_Q[\rho, G]=2\sum_{j,k}\frac{(p_j-p_k)^2}{p_j+p_k}\,|G_{jk}|^2
\label{eq:qfi}
\end{equation}
is the quantum Fisher information of $\rho$ with respect to $G$~\cite{BraunsteinCaves1994}. It measures how sensitive the state is to a small shift along the family, so that $\frac{1}{2}\sqrt{F_Q}$ is the speed at which the state moves in the Bures metric. It never exceeds four times the variance of the generator, $F_Q[\rho, G]\le4(\Delta G_\rho)^2$, with equality for pure states. For mixed states the inequality is strict whenever part of the fluctuation of $G$ comes from the populations of $\rho$, which do not move under the flow.

The modular flow is such a family, with $G=K$ and $\theta=s$, and its speed is the same all along the way: $K$ commutes with $\ee^{-iKs}$, and the Fisher information does not change under unitary conjugation. The path from $\rho$ to $\rho_s$ therefore has length $\tfrac s2\sqrt{F_Q[\rho, K]}$, and its endpoints cannot be farther apart than the path is long. Together with the variance bound, this gives, for every state and every $s\ge0$,
\begin{equation}
L(\rho, \rho_s)\le\frac{s}{2}\sqrt{F_Q[\rho, K]}\le s\,\Delta K_\rho\, .
\label{eq:thm}
\end{equation}
\Cref{eq:thm} is the standard Bures--geometric quantum speed limit for a unitary evolution, here applied to the modular flow generated by $K$~\cite{AnandanAharonov1990, Uhlmann1992,Taddei2013,delCampo2013,DeffnerCampbell2017,BraunsteinCaves1994}. In particular, when the reference state is thermal, the modular generator is directly related to the physical Hamiltonian, and one unit of modular flow corresponds to one thermal time.  

Indeed, for a Gibbs reference, one thermal time corresponds to $s=1$ and $\Delta K_\rho=\beta\,\Delta H_\rho$, so that the outer inequality becomes
\begin{equation}
\Delta H_\rho\ge k_BT\,L(\rho, \rho_{\tau_\beta})\, .
\label{eq:onestep}
\end{equation}
Thus, during one thermal time a state can cover no more Bures angle than its energy uncertainty in units of $k_BT$, that is, the uncertainty of the entropy operator in nats.

Three remarks are in order. First, the thermal time enters \cref{eq:thm,eq:onestep} as a real-time quantity: it is simply the duration of one unit of modular flow. Its analytic continuation is the period of the thermal circle, but the derivation never leaves real time, and no inequality has to be continued to imaginary time. Second, what is bounded is an uncertainty, not a change of entropy. In the following section, we show that the two are governed by different parts of the state. Third, the form of the bound depends on the convention for the fidelity: with the root fidelity used here the angle is $\arccos F$, whereas if the fidelity is defined as $\mathcal F=F^2$, we have the same bound with $\arccos\sqrt{\mathcal F}$.

The bound is most restrictive for a fully resolved record, one whose state becomes orthogonal to its previous one within one thermal time. In this case, $L=\pi/2$, and \cref{eq:onestep} requires $\Delta H_\rho\ge(\pi/2)k_BT$. The same threshold applies to the average energy. If $\rho$ and $\rho_{\tau_\beta}$ are orthogonal, their fidelity vanishes. To turn this into a statement about energy, we use the fact that any mixed state can be regarded as part of a pure state of a larger system, formed by the original system and an auxiliary one that does not evolve. By Uhlmann's theorem, the fidelity of two mixed states equals the largest overlap between pure states that represent them in this way. A vanishing fidelity therefore leaves no overlap at all. If the system evolves for one thermal time while the auxiliary system stays still, the pure state of the pair must itself become orthogonal to its initial value. This evolution is driven by the Hamiltonian of the system alone. Its average energy is therefore that of the system, $\mathrm{tr}\,\rho H$, and the lowest energy it can achieve is the ground energy $E_0$ of $H$. The Margolus--Levitin bound then applies, and requires the average energy to exceed $E_0$ by at least $(\pi/2)k_BT$ for orthogonality to be reached within one thermal time. Altogether,
\begin{equation}
\Delta H_\rho\ge\frac{\pi}{2}k_BT\, ,\qquad \mathrm{tr}\,\rho H-E_0\ge\frac{\pi}{2}k_BT\, .
\label{eq:cor}
\end{equation}
A record that becomes fully distinguishable within one thermal time must therefore carry at least $(\pi/2)k_BT$ of energy above its ground state, and an energy uncertainty at least as large.

\section{Where entropy and speed reside}
\label{sec:split}

The bound of \cref{eq:thm} is set by the uncertainty of $K$, while the entropy of a state is set by its average: in the reference, $\mathrm{tr}\,\sigma K=S(\sigma)$. This is why the energy uncertainty in \cref{eq:onestep} cannot be identified with $k_B T$ times a change of entropy. We now show that, near equilibrium, the first-order
change of entropy and the leading contribution to the quantum Fisher information depend on different matrix
elements of the deviation from equilibrium.

Start from the average. An identity that follows from the definitions alone relates it to the entropy,
\begin{equation}
S(\rho)-S(\sigma)
=
\mathrm{tr}\big[(\rho-\sigma)K\big]
-D(\rho\|\sigma)\, ,
\label{eq:firstlaw}
\end{equation}
where $D(\rho\|\sigma)=\mathrm{tr}\,\rho(\ln\rho-\ln\sigma)\geq0$ is the relative entropy. For a faithful finite-dimensional reference state $\sigma$, consider a sufficiently small perturbation $\rho=\sigma+\delta\rho$. The relative entropy is quadratic in $\delta\rho$, so that, to first order,
\begin{equation}
S(\rho)-S(\sigma)
=
\mathrm{tr}(\delta\rho\,  K) +\mathcal{O}(\delta\rho^2)\, .
\end{equation}
For a Gibbs reference, $K=\beta H+\ln Z$, and the linear term is $\beta$ times the change in mean energy. When this energy change is due to heat transfer, the relation reduces to the Clausius relation $\delta S=\delta Q/(k_B T)$, known in this context as the first law of entanglement~\cite{Blanco2013}.

Write $\delta\rho$ in the eigenbasis of $K$, which for a Gibbs reference is the energy basis. Its diagonal entries $\delta\rho_{jj}$ are the populations, i.e., changes in the occupation of each level. The off-diagonal entries $\delta\rho_{jk}$ ($j \neq k$) are the coherences between levels. To first order in $\delta\rho$, only the populations enter the change of entropy:
\begin{equation}
S(\rho)-S(\sigma)
=
\sum_j\kappa_j\,\delta\rho_{jj}
+\mathcal{O}(\delta\rho^2)\, .
\label{eq:pop}
\end{equation}
Turn now to the speed. Since $\sigma$ commutes with $K$, the reference does not move under the modular flow and $F_Q[\sigma,K]=0$; the leading contribution for $\rho$ is therefore of second order in $\delta\rho$. To compute it, \cref{eq:qfi} requires the eigenbasis of $\rho$. Let $P_\alpha$ denote the projectors onto the eigenspaces of $\sigma$, with distinct eigenvalues $\lambda_\alpha=\ee^{-\kappa_\alpha}$. Within each degenerate eigenspace, we choose a basis that diagonalizes the restriction of $\delta\rho$ to that subspace. For two distinct eigenspaces, with $\lambda_j\neq\lambda_k$, first-order perturbation theory mixes the corresponding eigenvectors with amplitudes proportional to $\delta\rho_{jk}/(\lambda_k-\lambda_j)$. In the resulting eigenbasis of $\rho$, the off-diagonal matrix elements of $K$ are
\begin{equation}
\langle j_\rho|K|k_\rho\rangle
=
\frac{(\kappa_k-\kappa_j)\delta\rho_{jk}}
{\lambda_j-\lambda_k}
+\mathcal{O}(\delta\rho^2),
\qquad \kappa_j\neq\kappa_k\, ,
\end{equation}
where $|j_\rho\rangle$ denotes an eigenvector of $\rho$. Matrix elements within a degenerate eigenspace of $K$ do not contribute at this order, since $K$ is proportional to the identity there. Inserting these matrix elements into \cref{eq:qfi}, and using that the eigenvalues of $\rho$ approach $\lambda_j$ to zeroth order, the denominators cancel the factor $(\lambda_j-\lambda_k)^2$, yielding
\begin{equation}
F_Q[\rho, K]
=
2\sum_{j\neq k}
\frac{(\kappa_j-\kappa_k)^2}{\lambda_j+\lambda_k}
|\delta\rho_{jk}|^2
+\mathcal{O}(\delta\rho^3)\, .
\label{eq:coh}
\end{equation}
Only the coherences connecting eigenspaces with different eigenvalues of $K$ contribute at leading order.

The connection between quantum coherence and quantum speed limits has been explored in several contexts~\cite{Mondal2016,Marvian2016}. Our result provides a specific realization of this connection for modular evolution: near a faithful reference state, the leading nonvanishing contribution to the quantum Fisher information is determined by the coherences between distinct eigenspaces of $K$, whereas the first-order variation of entropy is determined by population changes.

To leading order, then, the change in mean modular energy carried by a perturbation is fixed by its populations, whereas the speed at which the state becomes distinguishable along the modular flow is fixed by its coherences. A perturbation that only changes populations commutes with $K$ and does not move at all under the modular flow. Conversely, a perturbation that only introduces coherences between eigenspaces with different eigenvalues of $K$ moves under the flow, while leaving the entropy unchanged at first order.

This also shows why the Fisher-information bound in \cref{eq:thm} can be much sharper than the uncertainty bound near equilibrium: $\Delta K_\rho$ stays close to $\Delta K_\sigma$, the square root of the heat capacity, which comes entirely from the populations of the reference, whereas $F_Q$ sees only the coherences. A related separation between population and coherence contributions has been discussed in studies of quantum entropy production~\cite{Santos2019}, although the distinction here concerns the first-order change in entropy and the leading contribution to the quantum Fisher information, rather than entropy production itself. This makes precise why an energy uncertainty cannot
be identified with $k_BT$ times a change of entropy: the former is the standard deviation of $K$, whereas
the latter is, to first order, the change in its expectation value. Both are determined by populations in the $K$ eigenbasis, while the tighter Fisher-information bound additionally isolates the coherence contribution.

\section{Two-level records}
\label{sec:2LevelRecords}

The bounds of \cref{eq:thm,eq:cor} are sharp, and the simplest record shows it. Consider a two-level system with energy gap $E$, prepared in an equal superposition of its two levels. Its state is pure, so the Fisher information equals four times the variance and \cref{eq:thm} is saturated: the record becomes orthogonal after the time $\pi\hbar/E$. It can therefore be resolved within one thermal time if and only if
\begin{equation}
E\ge\pi k_BT\, ,
\label{eq:bound_T}
\end{equation}
and its mean energy above the ground state is then $E/2\ge(\pi/2)k_BT$, the minimum allowed by \cref{eq:cor}. Two-level records thus saturate both inequalities at once.

The same record illustrates how the average and the uncertainty of $K$ compare far from equilibrium. Measured against a thermal reference at the same temperature, its average excess of modular energy, i.e., the energy it holds above the thermal value in units of $k_BT$, follows from $K=\beta H+\ln Z$. Placing the ground level at zero, the record has average energy $E/2$, while the thermal state has $E/(\ee^{\beta E}+1)$, so that
\begin{equation}
\mathrm{tr}\big[(\rho-\sigma)K\big]=\beta\left(\frac{E}{2}-\frac{E}{\ee^{\beta E}+1}\right)=\frac{\beta E}{2}\tanh\frac{\beta E}{2}.
\end{equation}
Its uncertainty is instead $\Delta K_\rho=\beta\,\Delta H_\rho=\tfrac12\beta E$. The two coincide for $\beta E\gg1$. This does not contradict \cref{sec:split}: there the state was a small perturbation of the reference, whereas here it is a pure state far from it, carrying both a large energy and large coherences.

The minimal cost $(\pi/2)k_BT\simeq1.57\,k_BT$ invites a comparison with Landauer's bound, $k_BT\ln2\simeq0.69\,k_BT$~\cite{Landauer1961}. The two answer different questions. Landauer's bound is the heat dissipated in erasing a bit of information; the present one is the energy a record must hold to become fully distinguishable within one thermal time. Speed has a price of its own, beyond that of information. 

\subsection{Decohering records}
\label{subsec:decoherence}

Full resolution of the two-level record described above requires it to be pure. Suppose now that, before or while it evolves, the record has interacted with its surroundings, so that its coherence in the energy basis has been reduced by a factor $x\in[0,1]$:
\begin{equation}
\begin{split}
\rho_x &=\tfrac12\big(|0\rangle\langle0|+|1\rangle\langle1|
      +x\,|0\rangle\langle1|+x\,|1\rangle\langle0|\big) \\
      &= \frac{1}{2} \left(\begin{matrix}
          1 & x \\ x & 1
      \end{matrix} \right)\, ,
\end{split}
\end{equation}
where we have written the corresponding matrix in the basis $\left\{|0\rangle, |1\rangle \right\}$. Its populations, $\operatorname{tr}\rho_x H$ and
$\Delta H_{\rho_x}=E/2$ do not depend on $x$. The eigenvalues of $\rho_x$ are $p_\pm = (1\pm x)/2$ [adopting the notation of \cref{eq:bures}], related to the eigenvectors $|\pm\rangle = \left(|0\rangle \pm |1\rangle \right)/\sqrt{2}$. The off-diagonal elements of $H$ read as $-\langle + | H | -\rangle  = \langle - | H | +\rangle = E/2$, which are the only ones contributing to the Fisher information of $\rho$~\eqref{eq:qfi}, which reads in this case 
\begin{equation}
F_Q[\rho_x,H]=x^2E^2=4x^2(\Delta H_{\rho_x})^2 .
\label{eq:FQdeco}
\end{equation}
For a Gibbs reference,  $F_Q[\rho_x,K]=\beta^2F_Q[\rho_x,H]$ and $\Delta K_{\rho_x}=\beta\,\Delta H_{\rho_x}$, so the two bounds in \cref{eq:thm} differ exactly by the factor $x$:
while the uncertainty is blind to decoherence, the Fisher information is not. This is the separation of \cref{sec:split} seen from the record: decoherence in the energy basis removes the coherences, which set the speed, and does not alter the populations, which set the energy.

The free evolution of $\rho_x$, generated by the operator $U(t) = \ee^{-i H t/\hbar}$, can be followed exactly. In a time $t$ its
Bloch vector rotates by $Et/\hbar$ at fixed length $x$, and \footnote{To write the fidelity, we use the closed form for two qubits $\rho = \frac12(1 + \mathbf{r} \cdot \mathbf{\sigma})$ and $\rho' = \frac12(1 + \mathbf{s} \cdot \mathbf{\sigma})$ (written in the Bloch representation) 
\begin{equation*}
    F[\rho, \rho']^2 = \frac{1}{2} \left[1 + \mathbf{r} \cdot \mathbf{s} + \sqrt{1-r^2}\sqrt{1-s^2} \right]\, .
\end{equation*}
}
\begin{equation}
\begin{split}
F\big[\rho_x,\rho_x(t)\big]&=\Big[1-x^2\sin^2\frac{Et}{2\hbar}\Big]^{1/2}\, ,\\
D_{\rm tr}\big[\rho_x, \rho_x(t)\big]&=x\,\Big|\sin\frac{Et}{2\hbar}\Big| ,
\label{eq:Fdeco}
\end{split}
\end{equation}
where $D_{\rm tr}( \rho, \rho') = \frac{1}{2} \text{tr}|\rho - \rho'|$ is the trace distance. The largest Bures angle the
record ever reaches is $\arcsin x$, at $t=\pi\hbar/E$. For $x<1$ the record
never becomes orthogonal to its initial state, however long it evolves:
a full-rank state of a two-level system is orthogonal to no state at all.
Within one thermal time the record is best told apart from its initial
state at $t=\min(\tau_\beta,\pi\hbar/E)$, with the smallest error allowed
by quantum mechanics~\cite{Helstrom1976} \footnote{Here we assume equal prior probabilities for the two hypotheses. The smallest error is then $P_{\rm err} = \frac{1}{2}\left(1 - D_{\rm tr}[\rho_{\rm i}, \rho_{\rm f}] \right)$, with the trace distance evaluated between the initial and the evolved states.}
\begin{equation}
P_{\rm err}=\tfrac12\Big[1-x\,\sin\frac{\min(\beta E,\pi)}{2}\Big].
\label{eq:Perr}
\end{equation}
\Cref{eq:bound_T} is the case $P_{\rm err}=0$, which requires both $\beta E\ge\pi$
and $x=1$. For a record that decoheres, $E\ge\pi k_BT$ is necessary but no
longer sufficient. If instead the record starts pure and loses coherence while it evolves, $x = x(t)$ with $x(0) = 1$, its overlap with the initial pure state is
$F^2=\tfrac12[1+x(t)\cos(Et/\hbar)]$, which vanishes at $t=\pi\hbar/E$
only if $x(\pi\hbar/E)=1$.

\section{Accelerated observers and the Rindler horizon}

So far the reference state and its temperature were given. For a uniformly accelerated observer, instead, both are fixed by the motion itself. The bounds derived above then become limits on what an accelerated observer can resolve. 

When restricted to a Rindler wedge, the Minkowski vacuum appears thermal~\cite{Fulling1973,Davies1975} and the modular flow is the boost~\cite{BisognanoWichmann1975}. One unit of modular parameter is a boost rapidity of $2\pi$, which for an observer of proper acceleration $a$ lasts the proper time $\tau_{\beta, {\rm R}} = 2\pi c/a$. This is the thermal time at the Unruh temperature $T_U=\hbar a/2\pi ck_B$~\cite{Unruh1976,Crispino2008}, and it coincides with the period of the Euclidean continuation~\cite{GibbonsHawking1977}. A detector carried by the observer equilibrates at $T_U$; taking the
corresponding Gibbs state as the reference state, the bounds derived above apply to the detector, with $T=T_U$ and with one unit of boost as its thermal time. Orthogonal records are then resolvable within one thermal time only if
\begin{equation}
a\le\frac{4c\,\Delta E}{\hbar}\, ,
\label{eq:acc}
\end{equation}
and, for a two-level detector of gap $E$, only if $a\le2cE/\hbar$. We stress again that this analysis does not rely on the Euclidean continuation.

Close to the horizon the same reasoning can be recast as a statement about distance. A uniformly accelerated observer at proper distance $\ell$ from the Rindler horizon has $a=c^2/\ell$ and measures the local temperature $T=\hbar c/2\pi k_B\ell$. A two-level record of gap $E$ can be resolved in one local thermal time only at distances
\begin{equation}
\ell\ge\frac{\hbar c}{2E}\,.
\label{eq:horizon}
\end{equation}
Nearer the horizon the local thermal time is too short for the record to become orthogonal, however it is prepared. Every record of energy gap $E$ is thus surrounded by a \emph{resolution layer} of proper thickness $\hbar c/2E$ above the horizon, inside which it cannot be fully resolved within a local thermal time. The larger the gap, the thinner the layer, and one may ask how thin it can become. If one adopt the heuristic requirement that a localized record should not have an energy gap parametrically above the Planck energy $E_{\rm P}=\sqrt{\hbar c^5/G}$, i.e., $E\le E_{\rm P}$, \cref{eq:horizon} gives
\begin{equation}
    \ell \geq \frac{\hbar c}{2E_{\rm P}} = \frac{\ell_{\rm P}}{2}\, ,
\end{equation}
where $\ell_{\rm P}=\sqrt{\hbar G/c^3}$ is the Planck length. No record can then be fully resolved within a local thermal time closer to the horizon than about half a Planck length. This is of the same order of the scale usually assigned to the stretched horizon~\cite{tHooft1985,Padmanabhan:1986rs,Susskind1993}.

We conclude the section by discussing possible decoherence effects. Indeed, a decoherence of the kind described in \cref{subsec:decoherence} affects an accelerated record even in vacuum, provided its two levels source different long-range fields. Levels of definite parity have vanishing static dipole moments, so that this leading dipole contribution to decoherence is absent. If, instead, the static dipole moments of the two levels differ by $qd$, the Rindler horizon collects which-state information carried by soft radiation and dephases the superposition~\cite{DSW1,DSW2}. Equivalently, in the observer's frame, the record is exposed
to the low-frequency fluctuations of the Unruh bath~\cite{WG,GW,BM}. For the
electromagnetic case the decoherence time is
$\tau_{\rm D}\sim\epsilon_0\hbar c^6/(a^3q^2d^2)$~\cite{DSW2}. Measured in units of the local thermal time $\tau_{\beta, {\rm R}} = 2\pi c/a$, and considering the proper distance from the horizon $\ell$
\begin{equation}
\frac{\tau_{\beta, {\rm R}}}{\tau_{\rm D}}\sim 8\pi^2 \, \alpha_q\Big(\frac{d}{\ell}\Big)^2,
\qquad \alpha_q=\frac{q^2}{4\pi\epsilon_0\hbar c}\, .
\label{eq:TD}
\end{equation}
There is no temperature dependence: the coherence lost per unit of thermal time depends only on the coupling and on how far the record is from the horizon relative to its size. At the smallest distance allowed by \cref{eq:horizon}, $\tau_{\beta,{\rm R}}/\tau_{\rm D}\sim8\pi^2\alpha_q(2dE/\hbar c)^2$, which is small whenever the record is much smaller than the reduced wavelength $\hbar c/E$ of its own transition, the condition under which it can be treated as a dipole at all. 
Horizon decoherence therefore leaves \cref{eq:bound_T,eq:acc,eq:horizon} unchanged: setting $\tau_{\beta,{\rm R}}\sim\tau_{\rm D}$ in \cref{eq:TD}, it would compete only at $\ell\sim2\pi\sqrt{2\alpha_q}\,d\simeq0.8\,(q/e)\,d$. For a record whose static dipole difference does not exceed about one elementary charge times its size, this lies closer to the horizon than the size of the record itself.

\section{Discussion}

The thermal time thus acts as a unit of distinguishability. In one thermal time a state can cover at most the fluctuation, in nats, of the entropy it carries relative to its reference, and less when part of that fluctuation is classical, carried by the populations of the modular basis. The Euclidean route recalled in the Introduction fails on the quantity, not on the scale: the period of the thermal circle is indeed the thermal time, but what a speed limit bounds in that time is the fluctuation of the entropy operator, not a change of entropy.

Through the Unruh effect these results carry over to gravitational settings. By the equivalence principle, for a static observer close to a nonextremal horizon, the local geometry is Rindler. If the field is in a stationary state that is regular across the horizon and thermal with respect to Killing time--the Hartle--Hawking state~\cite{Hartle:1976tp}--the observer measures the Hawking temperature blueshifted by the Tolman factor. \Cref{eq:horizon} holds locally, with $\ell$ the proper distance from the horizon. The separation between populations and coherences may also be of interest for thermodynamic approaches to gravitational dynamics, in which the Clausius relation on local horizons is assumed together with an entropy proportional to area~\cite{Jacobson1995,Padmanabhan2010}. \Cref{eq:pop} shows that the population part of a perturbation obeys the Clausius relation exactly at first order, while \cref{eq:onestep,eq:cor} fix which perturbations an accelerated observer can resolve within a thermal time, and at what minimal energy.

The Maldacena--Shenker--Stanford bound on chaos uses the same thermal strip to limit growth rates~\cite{MSS2016}; the limit discussed here concerns distinguishability instead, and it is saturated by elementary two-level records.

\section*{Acknowledgments} 
MC and APS acknowledge financial support by the INFN TEONGRAV initiative. APS is also supported by the MUR FIS2 Advanced Grant ET-NOW (CUP:~B53C25001080001). MT acknowledges that this work falls within the scope of the COST Action CA23130 ``Bridging high and low energies in search of quantum gravity''. During the preparation of this work the authors used generative AI tools (Anthropic Claude and OpenAI ChatGPT) to assist with drafting and with numerical checks. The authors reviewed and edited all content and take full responsibility for it.


\bibliographystyle{apsrev4-1}
\bibliography{Refs.bib}

\end{document}